# Raw Pointers, Refined: Agentic Verification of Unsafe Rust

STEFAN WEIGL-BOSKER and RYAN FANCHIOTTI, New York University, USA
KRISTOFER GAUDEL, University of Waterloo, Canada
NICO LEHMANN, University of Chile, Chile
RANJIT JHALA, UC San Diego, USA
EVAN JOHNSON, New York University, USA

Rust shows that it is possible to build blisteringly quick systems software *almost* without sacrificing memory safety. Almost, because real-world Rust builds upon foundational crates that use `unsafe` raw-pointer operations which fall outside the purview of the Rust compiler. *Endogenous* verification, which starts with contracts that characterize the safe usage of low-level primitives and checks that the code built on top of them satisfies the contracts, is a classical remedy, but has historically been hard to scale, as it required human experts to painstakingly annotate the code with detailed contracts and invariants. We present CENTRIFUGE, which uses AI agents that flip this cost-benefit analysis. First, we develop refinement type contracts for Rust’s `core` and `alloc` libraries that track the *spatial provenance* of raw pointers, capturing subtleties such as out-of-bounds pointer arithmetic, zero-sized accesses and overflow. Second, we show how CENTRIFUGE delegates the labor of annotation to an agent that formalizes the invariants of a crate’s types and traits, and then lifts contracts up the call graph until FLUX verifies the code. Third, we describe the challenges that arise in practice, such as bit-packing, modular arithmetic and concurrency, and the new verification constructs we introduced to circumvent them. Finally, we evaluate CENTRIFUGE on 17 low-level crates, where it verifies 91.6% of 4,891 functions and pinpoints twelve bugs, showing that agentic endogenous verification is a practical way to prevent classes of memory safety errors at compile time.

CCS Concepts: • **Software and its engineering** → **Software verification**; *Formal software verification*; • **Theory of computation** → *Program verification*; *Type theory*.

Additional Key Words and Phrases: Rust, refinement types, pointers, verification

## 1 Introduction

Rust shows that it is possible to build blisteringly quick systems software without sacrificing memory safety. Almost. In reality, as with almost all other languages, real-world Rust software builds upon foundational libraries (crates) that use low-level primitives and *raw pointer* operations that fall outside the purview of the Rust compiler, and which must be explicitly marked as `unsafe` to ensure they are carefully vetted to avoid introducing memory-safety issues.

One approach to solve this problem is via *endogenous* formal verification [13, 52] of the safety of raw-pointer operations which starts with API contracts that characterize safe usage of low-level primitive operations (*e.g.* on raw pointers), and then verifies that code built *on top of* the primitives satisfy the contracts. (This is in contrast to the *exogenous* approach where verifiers like DAFNY, $F^\star$ and VERUS are used to build greenfield applications against an *application-level* functional correctness property *e.g.* serializability, correctness of parsing or encryption.) Historically, endogenous verification has been hard to scale as it required a human expert to understand the inner workings of non-trivial codebases, to then painstakingly annotate procedures and loops with the detailed contracts and invariants needed to prove safety and without which, the verifier would flag “false-positives” all over the codebase.

Around early 2026, frontier coding agents became expert enough to write very non-trivial annotations, completely flipping the cost-benefit analysis of endogenous verification. In this paper, we

Authors’ Contact Information: Stefan Weigl-Bosker; Ryan Fanchiotti, New York University, USA; Kristofer Gaudel, University of Waterloo, Canada, kgaudel@uwaterloo.ca; Nico Lehmann, University of Chile, Chile, nlehmann@dcc.uchile.cl; Ranjit Jhala, UC San Diego, USA, rjhala@ucsd.edu; Evan Johnson, New York University, USA, enj8654@nyu.edu.

show how to exploit these agents to build Centrifuge, a system that uses Flux's refinement types to check the safety of raw-pointer operations in unsafe Rust via endogenous formal verification. We develop our approach via the following contributions.

**1. Specification (§3).** Our first contribution is a collection of *refinement type contracts* for parts of Rust's `core` and `alloc` crates that specify how various operations related to raw pointers, slicing, allocation, pointer arithmetic, *etc.* should be used to ensure *spatial* memory safety for Rust code. Our contracts refine each raw pointer with its *spatial provenance*: the `base` of its allocation, its current `addr`, and the `size` remaining to the end of the allocation. Over these indices, we formalize the spatial safety rules that the Rust documentation states in plain English, and use them to specify 70 methods of `core::ptr` in about 500 lines, each annotated with the clauses of the documentation it encodes, so the trusted contracts can be audited against their source. The contracts capture the subtleties of Rust's rules. For example, merely *computing* an out-of-bounds pointer with `add` or `offset` is undefined behavior, so we check pointer arithmetic and not just dereferences, and a zero-sized access is permitted through a dangling pointer but forbidden through null. As the indices are mathematical integers, the contracts also track overflow: every allocation must end within the address space and have a size that fits in an `isize`, so pointer arithmetic cannot sneakily wrap around.

**2. Delegation (§4).** Our second contribution is the Centrifuge agent, which delegates the labor of writing contract annotations to an AI. Centrifuge starts by running the Flux verifier on the target crate to check that the latter uses the `core` contracts correctly. Flux flags hundreds of errors across the codebase, depending on its size, and then the job of the agent is to write modular refinement type annotations that help Flux verify the code (and hence, eliminate the errors). At this juncture, we found that the best strategy was not to blindly write annotations but instead, to instruct the agent to use the errors *and* the code *and* the comments in it to formalize the key abstractions, *i.e.* the invariants on the *types* and *traits* used by the crate, as Flux refinement annotations. The type invariants let Flux locally prove the preconditions at many pointer-access sites, replacing them with a smaller set of errors pinpointing places where it cannot prove the type invariants hold. The agent is instructed to then analyze the code following the function call graph in a bottom-up fashion, writing contracts that capture the key invariants and pointer-safety requirements for each function, proceeding up the call graph until all errors are removed (or flagging failing methods for manual inspection).

**3. Verification (§5, §6, §7).** Our third contribution is a qualitative description of how the agentic verification process works in practice (§5) together with a description of various technical challenges that we encountered that required new verification techniques (§6), and some of which we identify as important avenues for future work (§7). We found that several crates required bitwise reasoning on integers to verify “bit-packing” idioms in the code, or non-linear arithmetic to verify pointer alignment. Similarly, we found that Rust crates pervasively use traits to abstract over families of operations, even with low-level code, and that these require non-trivial contracts to modularize the verification across the trait declaration and implementation. Finally, we present examples of cases where non-trivial loop invariants are needed and how the AI is able to swiftly provide the hints needed to enable synthesis and verification. The above sometimes require reasoning *e.g.* over bit-vectors or modular arithmetic, that chokes the SMT solvers that Flux uses. We show how to circumvent this problem via two new verification constructs that require additional annotations that Centrifuge readily generates when needed.

**4. Evaluation (§8).** Our last contribution is an empirical evaluation of the effectiveness of Centrifuge across 17 low-level Rust crates totalling 31K lines of code. We found that after writing 3,018 lines of refinement annotations, Centrifuge was able to successfully verify 91.6% of 4,891 functions. A key aspect of the endogenous approach is that while the contracts for `core` and `alloc` have to be assiduously audited, the annotations written for the crates *do not* as long as they do not bubble up to become contracts on the public methods (and hence, obligations of the public clients) of the crate, or belong to the failing methods flagged for manual inspection. Finally, we found that the methodology of “lifting the contracts up the call graph” to localize verification failures to specific functions helped Centrifuge pinpoint 12 bugs in several production crates, indicating that agentic endogenous verification is a viable complement to existing QA practices, with the potential to cheaply prevent various classes of errors at compile time.

## 2 Related Work

**Dynamic Spatial Memory Safety.** Dynamic techniques like CCured [38], Checked-C [11], Fil-C [40], AddressSanitizer [50] and SoftBound [36] enforce spatial and temporal memory safety by instrumenting the code to track pointer provenance and bounds as meta-data that can be used to check and prevent invalid accesses as runtime safety violations. For Rust, Miri [20] can provide these dynamic checks (and more), BorrowSanitizer [32] aims to do it across foreign function boundaries, and CHERI [60] does them in the hardware for any language. Unlike our work, dynamic methods add runtime overhead, and delay identifying safety issues.

**Static bug-finding for unsafe Rust.** Rudra [3] uses lightweight, pattern-based analyses of the compiler’s intermediate representations to flag unsound idioms. MirChecker [26] runs numerical and symbolic abstract interpretation over MIR to report potential runtime panics and memory-safety errors. Yuga [39] combines pattern matching with alias analysis to find incorrect lifetime annotations on `unsafe` code. Symbolic execution [27] and bounded model checking [58] explore program paths up to a bound to find panics and undefined behavior. These tools are designed as bug-finders: they trade soundness for automation and scale, and so may miss errors.

**Agentic Formal Methods.** Our work focuses on verifying *endogenous* properties like safe usage of the raw pointer API in existing Rust crates. In contrast, the bulk of prior research on agentic formal methods has focused on *exogenous* verification of application-level correctness properties of greenfield code that is itself being generated agentically in a verification-friendly language like $F^\star$ [18] or Verus [62] or Dafny [41], or by translating the original code into a proof assistant [17]. Translational approaches are typically restricted to subsets of Rust owing to the difficulty inherent in modeling the full semantics of common programming languages like C and Rust, and hence are unlikely to scale to the low-level crates we target. We expect, however, that the approach presented here could be replicated with other Rust verifiers like Verus [23], Prusti [2], or Creusot [8], modulo their respective coverage of Rust features. Differences in the compactness of specification and annotation mechanisms (Hoare logic vs. types) and efficiency of verification could affect the token costs and performance of the agent.

**Agentic Binary verification.** Recent work has looked at directly verifying *binaries* using agents, by compiling a program to an architecture like RISC-V, with a formally defined semantics, and then using interactive theorem provers to prove properties of these programs at the instruction or sub-instruction level [21]. While this provides foundational guarantees about the actual executable code, it remains inefficient as binaries usually contain orders of magnitude more code than the source code they were compiled from. Binary verification also requires creating trusted, non-trivial specifications for the operating system being used and for the overall correctness property that is to be verified. In contrast, we focus on modular, source-level verification of lightweight specifications, which is certainly faster for the verifier that can check thousands of source lines in seconds (vs hundreds in minutes), and, we speculate, faster for agents to analyze, while producing artifacts that are easier for humans to audit.

# 3 Specification

We start with our formalization of Rust pointers (§3.1), and how Centrifuge uses it to find a previously unknown memory-safety vulnerability in `thin-vec` [34], a crate used in Mozilla’s Firefox browser (§3.2).

## 3.1 The Flux-Ptr model

Flux-Ptr formalizes the *spatial* memory safety of Rust pointers. We deliberately exclude temporal safety from the model for two reasons. First, spatial safety violations are among the most common memory-safety bugs in unsafe Rust [6, 42, 61]; restricting Flux-Ptr to them yields a lightweight model that scales to a large corpus of real-world crates (§5) and supports a fast agentic loop (§4). Second, even *specifying* temporal safety for unsafe Rust code remains an active research problem [19, 20, 59].

**Tracking Spatial Provenance.** To model spatial safety for Rust pointers, we refine pointers with their *spatial provenance*, *i.e.*, the spatial aspects of provenance. Specifically, each pointer is refined by a record of sort `ptr` with three integer fields: the pointer’s `base`, `addr`, and `size`. We write `*mut[p] T` (or `*const[p] T`) for a mutable (or constant) pointer to `T` with provenance `p`, where `p.base` is the start of the allocation that the pointer refers to, `p.addr` is its current address (*i.e.*, the actual value of the pointer), and `p.size` is the number of bytes from `addr` to the end of the allocation. While slightly unintuitive, defining `size` as the bytes remaining from `addr` (rather than the size of the whole allocation) follows the object-size queries of production compilers (such as GCC [14] and LLVM [28]), which report the number of bytes from a pointer to the end of its object, and it simplifies the specifications that describe when a pointer is safely dereferenceable.

In a function signature, an argument of type `*mut[@p] T` binds the provenance of the argument to the name `p`, so that the rest of the signature can refer to it. We also write `*mut[b, a, s] T` to give the `base`, `addr`, and `size` of the provenance separately, and `*mut{p: ...} T` for a pointer whose provenance `p` satisfies a predicate, *e.g.*, `*mut{p: p.addr != 0} T` for a non-null pointer. With these, Flux-Ptr tracks facts about pointer provenance from the operation that creates them. For instance, `[T]::as_ptr()` (Figure 1) returns a `*const[p] T` with `p.base == p.addr != 0` and `p.size` equal to the slice’s length in bytes. By contrast, `ptr::dangling()` guarantees only `p.addr != 0` and `p.size == 0`, so the resulting `*mut[p] T` has no bytes to access.

**Safety Requirements.** For each operation on raw pointers, the Rust standard library specifies in its documentation a set of *requirements* for it to be safe [46]. Flux-Ptr encodes the requirements concerning spatial safety as refinement types which Flux checks at each call site. Consider, for example, the function `ptr::write`, which writes a value of type `T` through a raw pointer `dst`. Its documentation lists two safety requirements: (1) “`dst` must be properly aligned”, and (2) “`dst` must be valid for writes or `T` must be a ZST” (a *zero-sized type*, such as `()`), where *properly aligned* and *validity* are defined elsewhere.

**Alignment.** The documentation defines proper alignment by the pointee type, *i.e.*, a “`*const T` must be aligned to `align_of::<T>()`”. We formalize alignment as a refinement-level function.

```
fn aligned_to(p: ptr, a: int) -> bool { p.addr % a == 0 }
```

With this, a pointer `*const[p] T` is properly aligned if `aligned_to(p, T::align())`, where `T::align()` is an *associated refinement* [25], a refinement-level function denoting the alignment of `T`. Similarly, the associated refinement `T::size()` denotes the size of `T`.

**Validity.** Unlike alignment, validity is relative to the specific number of bytes that a given access reads or writes. While “the precise rules for validity are not determined yet”, the documentation lists a minimal set of requirements for a pointer to be valid for a given access. For spatial safety, these

```rust
fn as_ptr(self: &[T][@len]) -> *const{p: p.base == p.addr && p.addr != 0 && p.size == len * T::size()} T

fn dangling() -> *mut{p: p.addr != 0 && p.size == 0} T

unsafe fn write(dst: *mut[@p] T, val: T)
   requires (T::size() == 0 || valid(p, T::size())) && aligned_to(p, T::align())

unsafe fn add(self: *mut[@p] T, count: usize) -> *mut[p.base, p.addr + n, p.size - n] T
   requires n == 0 || (p.base <= p.addr && n <= p.size)
   where n = count * T::size()
```

Figure 1. Excerpt of the Flux-Ptr specifications for raw pointer operations (simplified).

requirements reduce to three: (1) a null pointer is never valid, (2) every non-null pointer is valid for zero-sized accesses, and (3) for non-zero-sized accesses the pointer must also be *dereferenceable*. For an access of `n` bytes, we define validity accordingly:

```rust
fn valid(p: ptr, n: int) -> bool { p.addr != 0 && (n == 0 || dereferenceable(p, n)) }
```

**Dereferenceability.** Dereferenceability, in turn, depends on the `base` and `size` of the provenance. According to the documentation, “a pointer is dereferenceable if the memory range of the given size starting at the pointer is entirely contained within the bounds of” the allocation it is derived from. We define this in Flux as:

```rust
fn dereferenceable(p: ptr, n: int) -> bool { p.base <= p.addr && n <= p.size }
```

For an access of `n` bytes, `p.base <= p.addr` ensures that the range does not start before the allocation, and `n <= p.size` that it does not extend past its end.

**Enforcing Safety via Specifications.** With these definitions in place we can specify `ptr::write`, as shown in Figure 1. The figure also shows the specification of `ptr::add`, which returns a new pointer whose provenance keeps the `base` of `p`, moves `addr` forward by the offset `n` in bytes, and shrinks `size` by the same amount, so that the result stays within the allocation of `p`.

## 3.2 Proving Safety and Finding Bugs with Flux-Ptr

Let’s see how Flux-Ptr finds and prevents a memory-safety bug in `thin-vec` [34], a widely used production crate developed by Mozilla that implements `ThinVec<T>`, a vector optimized to take less space than the standard `Vec<T>`. A `Vec<T>` stores its pointer, length, and capacity inline, taking three words. A `ThinVec<T>` instead is a single pointer to a heap allocation that holds a `Header` with the length and capacity, followed by the elements. This makes the vector itself a single word, but every access to the length must go through the pointer. For ZSTs such as `()`, however, `ThinVec` avoids the allocation and repurposes the pointer’s address to store the length. The length is stored as `len + 1` to keep the pointer non-null when the vector is empty. To handle both cases, methods that update the length call `set_len_non_singleton`, which checks whether `T` is a ZST and, if so, updates the address instead of the header.

**A missed ZST check causes an out-of-bounds write in safe Rust.** Every method that updates the length calls `set_len_non_singleton`, except `insert` (Figure 2). Instead, `insert` calls `set_header_len`, which writes through `self.ptr` as if it pointed to a `Header`. For a ZST vector of length $n$, this is an out-of-bounds write to address $n + 1$, since the pointer has no allocation behind it. The bug is reachable from safe code: calling `insert(0, ())` on an empty `ThinVec<()>` segfaults.

**Finding and preventing the bug with Flux-Ptr.** Flux-Ptr rejects this buggy code at compile time. The ZST pointer is created from an integer rather than an allocation, so its provenance is `[x,`

```rust
#[refined_by(ptr: ptr)]
struct ThinVec<T> {
    ptr: *mut[ptr] Header,
}

impl<T> ThinVec<T> {
  unsafe fn set_header_len(
    self: &mut ThinVec<T>[@v],
    len: usize
  )
    requires valid(v.ptr, size_of::<Header>())
  {
    (*self.ptr)._len = len;
  }

  pub fn insert(&mut self, idx: usize, elem: T) {
    ...
    unsafe {
      let ptr = self.data_raw();
      let src = ptr.add(idx);
      let dst = ptr.add(idx + 1);
      ptr::copy(src, dst, old_len - idx);
      ptr::write(src, elem);
      self.set_header_len(old_len + 1);
      // BUG: always assumes a header
    }
  }
}
```

Figure 2. Memory safety bug in `ThinVec::insert` (`thin-vec` 0.2.21, simplified). The precondition on `set_header_len` is ours.

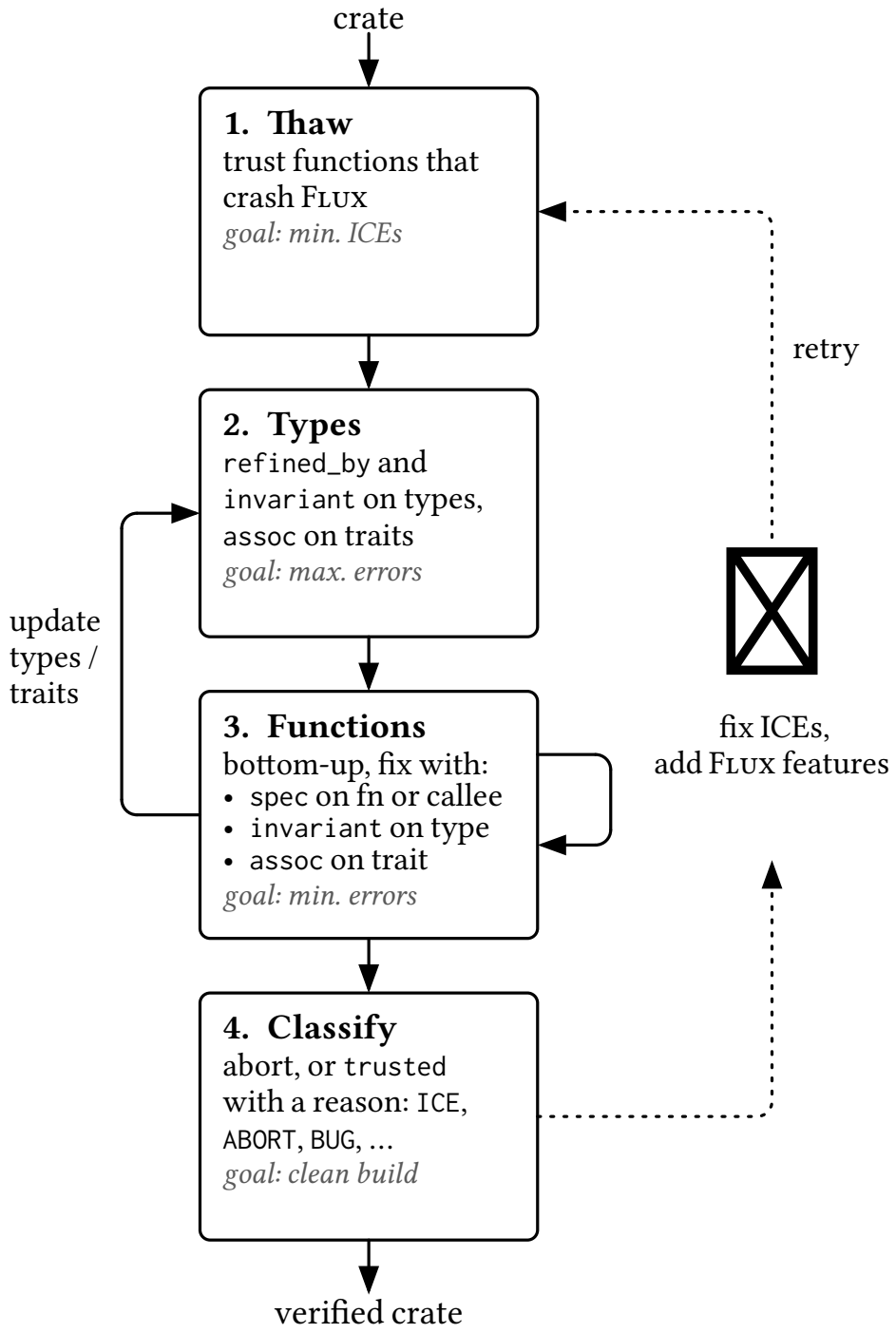

Figure 3. CENTRIFUGE workflow: Phase 3 works up the call graph one function at a time, returning to Phase 2 if needed. Dotted arrows denote human intervention.

`n + 1, 0]`: a non-null address with no bytes to access. Starting with no specifications on `thin-vec`'s functions, FLUX reports an error at the dereference in `set_header_len` since writing through `self.ptr` requires `size_of::<Header>() <= self.ptr.size`. FLUX cannot prove this, since `self.ptr` may be a ZST pointer whose `size` is 0. To formalize this requirement, we add the precondition `valid(v.ptr, size_of::<Header>())` to `set_header_len` (Figure 2), which moves the obligation to its callers. FLUX verifies the call in `set_len_non_singleton`, which calls `set_header_len` only when `T` is not a ZST, but rejects the call in `insert`, which makes it unconditionally. Conversely, once the upstream fix replaces `set_header_len` with `set_len_non_singleton`, FLUX verifies `insert`, proving that it never writes outside the vector's allocation.

## 4 The CENTRIFUGE Agent

CENTRIFUGE organizes the work of annotating a crate so that a coding agent can carry it out with minimal human intervention. The agent first formalizes the invariants of the crate's types and traits; FLUX then reports errors in the methods that violate them or fail pointer-safety preconditions, which the agent eliminates with contracts and loop-invariant hints (Figure 3).

**The harness.** CENTRIFUGE drives the agent with a short set of instructions, and a *harness* of scripts that structure the work into small, checkable steps. At the start of a session, the harness extracts the crate's *type graph* and *call graph*, and orders the types and functions into two lists of *targets*, such that every target comes after the targets it depends upon. The agent then works bottom-up through the lists, dependencies before dependents, and types before functions. For each target, the harness runs FLUX on *just* that target, under a timeout, and reports the refinement errors and their context.

**Phase 1: Thaw.** Flux is a research tool, and some crates exercise corners of Rust that cause it to crash with an internal compiler error (ICE) before checking any code. The harness *thaws* the crate by systematically marking each crashing function as `trusted`, with a reason that records the crash site, so Flux can check the rest of the crate and human developers can address the crashes at a later date.

**Phase 2: Types.** Next, the agent processes the crate’s types. For each `struct` or `enum`, it reads the definition together with its documentation comments, identifies the core invariant, *e.g.* that a length is at most the capacity, or that a pointer is non-null and valid for some number of bytes, and expresses it via `refined_by` and `invariant` annotations, as shown in §5. Similarly, it declares associated refinements on traits that abstract over such types (§5.2). Each invariant lets Flux discharge pointer-safety preconditions, but also adds an obligation wherever a value of the type is constructed or updated; the resulting errors pinpoint where further annotations are needed.

**Phase 3: Functions.** For each function with a refinement error, before writing any contract, the agent lists its callees and their contracts to identify which callee output flows to the site of each error. It then fixes the error by adding a contract to the function or a callee, strengthening an upstream type `invariant`, or refining an upstream associated refinement. The agent does not advance to the next function until the current one passes or is aborted. The agent is forbidden from using `trusted` annotations to silence errors, as these would vacuously “verify” a crate without proving anything.

**Phase 4: Classify and abort.** If errors remain after these fixes, the agent *aborts*: it logs the function, the Flux error and why each fix failed, and moves on. The one exception is a solver *timeout*, which is not a bug in the specification but a failure of the solver to converge, and so the agent marks the function as `trusted`, while *keeping* its contract, so that its callers are still checked against it. Every `trusted` annotation is marked with a reason whose prefix classifies it as a crash (`ICE`), a Flux limitation (`ABORT`), a solver timeout (`TIMEOUT`), a deliberate assumption such as a model of an external function (`ASSUMED`), or a genuine defect in the crate (`BUG`), as tallied in §8.

**Human Intervention.** Finally, a human expert inspects the aborted functions for gaps in Flux’s expressiveness. Gaps that recur across crates become new Flux fixes or features or API refinements (§6), and restarts the agent; the rest are fundamental limitations for future work (§7).

# 5 Verification

Next, we illustrate Centrifuge’s verification strategy using examples of the different annotations for types, traits, methods and loops generated to verify spatial memory safety.

## 5.1 Types

The crates we target are structured around core *types* that encapsulate the invariants needed for safe pointer operations. As these invariants are beyond Rust’s type system, they are usually stated only in comments; Centrifuge uses these comments, and how the values are used across the crate, to state them precisely as Flux annotations. Flux tracks the values of a type’s fields with *indices*, refinement-level values that are constrained by `invariant` annotations.

**Struct: `Bytes`.** The `bytes` crate is a widely used library providing utilities for working with byte buffers in networking code. Figure 4 shows the specification for a `Bytes` value that implements a cheaply cloneable *view* into a byte buffer. The struct’s payload is the `len` bytes starting at `ptr`. Operations like `advance` and `slice` move `ptr` forward or shrink `len` without copying, so `ptr` is usually not the start of the underlying allocation, which is instead stored in the `data` field, so that it can be freed, reference counted or turned back into a vector. Centrifuge annotated the `Bytes` struct with indices `ptr` and `len` that correspond to the values of the eponymous fields. Next, it used an `invariant` annotation `okPtr(ptr, len)` to state that the raw pointer `ptr` is valid for `len` bytes.

```
fn okPtr(p: ptr, len: int) -> bool {
  p.base <= p.addr && 0 <= p.size && len <= p.size
}

fn okData(p:ptr,base:int,end:int,vt:Vtab) -> bool {
  (vt.buf => base == p.base && end == p.addr + p.size)
  && (vt.odd_base => !even(p.base))
  && (!vt.odd_base && vt.buf => even(p.base))
}

#[refined_by(
    ptr: ptr, len: int,
    dbase: int, dend: int, vt: Vtable
)]
#[invariant(okPtr(ptr, len))]
#[invariant(okData(ptr, dbase, dend, vt))]
struct Bytes {
  ptr:    *const[ptr] u8,
  len:    usize[len],
  data:   AtomicPtr<()>[dbase, dend],
  vtable: &Vtable[vt],
}
```

Figure 4. Refined specification for `Bytes`.

```
fn realCap(size_of: int, cap: int) -> int {
  if size_of == 0 { usize::MAX } else { cap }
}

fn okLen(len: int, cap: int, size: int) -> bool {
  len <= realCap(size, cap) &&
  len <= realCap(size, isize::MAX) &&
  cap <= isize::MAX
}

fn okHead(head: int, size: int)  -> bool {
  head <= size && (size == 0 || head < size)
}

#[refined_by(head:int, len:int, cap:int, ptr:ptr)]
#[invariant(okLen(len, cap, T::size()))]
#[invariant(okHead(head, realCap(T::size(), cap)))]
struct VecDeque<T, A: Allocator = Global> {
  head: usize[head],
  len:  usize[len],
  buf:  RawVec<T, A>[cap, ptr],
}
```

Figure 5. Refined specification for `VecDeque`.

**Struct: `VecDeque`.** The `VecDeque` struct shown in Figure 5 is the double-ended queue of Rust's standard library, implemented as a growable *ring buffer*. The elements live in a `RawVec` buffer `buf` of capacity `cap`. They start at the physical slot `head` and occupy `len` consecutive slots, *wrapping around* to slot 0 when they reach the end of the buffer. The logical element `i` is stored at physical slot `head + i`, minus `cap` if that is past the end. Centrifuge annotated the `VecDeque` struct with indices `head` and `len` that track the values of the corresponding fields, and with indices `cap` and `ptr` that track the capacity and pointer of the `RawVec` buffer. Centrifuge transcribed the comments on the fields almost word for word into the invariants `okHead` and `okLen`, which keep the ring-buffer index arithmetic within the allocated bounds. The logical function `realCap` accounts for ZSTs (§3.2), whose buffers have capacity 0.

**Enum: `SmallVec`.** `SmallVec` is a vector library used in Firefox's `stylo` engine, the Rust compiler itself, and the Tokio async runtime. It implements a *small vector optimization*: a limited number of elements are stored *inline* in the `SmallVec` itself, and are *spilled* to a heap allocation only when they exceed that limit. Figure 6 shows the specification of `SmallVecData`, the `enum` that holds the elements, whose indices track whether the data is inline (`in`), its length (`len`), its capacity (`cap`) and its storage (`ptr`). Centrifuge refined each *variant* with the values it may be built from, and the indices it yields. The `Inline` variant takes a buffer `mb` whose storage `fits` the inline capacity `A::in_cap()`, which becomes its `cap`. (Its `len` is a placeholder, as the length of inline data is kept in the outer `SmallVec`.) The `Heap` variant takes an aligned pointer `p` to the base of an allocation, and a length of at most `A::heap_cap(p.size)`, the number of elements that fit in it, which becomes its `cap`. Either way, the invariants `okCap` and `fits` ensure that the storage is aligned and has room for `cap` elements.

**Collection Invariants: `bumpalo`.** Bumpalo [12] is a bump allocator used in the Firefox browser [35], the Wasmtime WebAssembly runtime [4] and the Deno JavaScript runtime [9]. `bumpalo` is an *arena* allocator: a `Bump` value owns a singly linked list of *chunks*, large blocks obtained from the system allocator, and hands out small allocations from the newest chunk. Figure 7 shows the specification for the `ChunkFooter` struct stored at the end of each chunk, which records where the chunk starts (`data`), the `layout` it was allocated with, the *bump finger* `ptr` that separates the free space (below) from the handed-out values (above), and a link `prev` to the previous, older chunk. To allocate,

```rust
fn at_base<A: Array>(p: ptr) -> bool {
  p.addr == p.base && 0 < p.addr &&
  p.addr % A::Item::align() == 0
}

fn fits<A: Array>(p: ptr, cap: int) -> bool {
  at_base::<A>(p) &&
  cap * A::Item::size() <= p.size
}

fn okCap<A:Array>(in:bool, cap:int, len:int) -> bool {
  (in => cap == A::in_cap()) && (!in => len <= cap)
}


#[refined_by(in: bool, len: int, cap: int, ptr: ptr)]
#[invariant(okCap(in, cap, len))]
#[invariant(fits(ptr, cap))]
enum SmallVecData<A: Array> {
  // inline data variant
  Inline({MaybeUninit<A>[@mb] |
          fits(mb.ptr, A::in_cap())})
  -> SmallVecData<A>[true, 0, A::in_cap(), mb.ptr],

  // heap data variant
  Heap({NonNull<A::Item>[@p] | at_base::<A>(p)},
        {usize[@len] | len <= A::heap_cap(p.size)})
  -> SmallVecData<A>[false,len,A::heap_cap(p.size),p]

}
```

Figure 6. Specification for `enum SmallVecData`.

```rust
fn okFooter(p: ptr) -> bool {
  p.base <= p.addr && ChunkFooter::size() <= p.size
  && p.addr % ChunkFooter::align() == 0
}
fn okFinger(d: ptr, f: ptr) -> bool {
  f.base == d.base && d.addr <= f.addr
  && f.addr <= d.addr + d.size - ChunkFooter::size()
  && f.addr + f.size == d.addr + d.size
}
fn okData(d: ptr, align: int) -> bool {
  d.base == d.addr && d.addr % align == 0 &&
  ChunkFooter::size() <= d.size
}

#[refined_by(data: ptr, align: int)]
#[invariant(okData(data, align))]
struct ChunkFooter {
  data:   NonNull<u8>[data],
  layout: Layout[data.size, align],
  prev:   Cell<NonNull<ChunkFooter>{p: okFooter(p)}>,
  ptr:    Cell<NonNull<u8>{f: okFinger(data, f)}>,
  allocated_bytes: usize,
}

#[invariant(pow2(MIN_ALIGN) &&
            MIN_ALIGN <= CHUNK_ALIGN)]
pub struct Bump<const MIN_ALIGN: usize> {
  footer: Cell<NonNull<ChunkFooter>{p: okFooter(p)}>,
  alloc_limit: Cell<Option<usize>>,
}
```

Figure 7. The Chunk list of `bumpalo`'s allocator.

bumpalo moves the finger down, rounds it down for alignment, and checks that it has not passed `data`. When the `Bump` is dropped or reset, it walks the `prev` links and frees every chunk, until it reaches a static, zero-capacity `EMPTY_CHUNK` whose `prev` points to itself.

Centrifuge's invariant `okData` states that `data` is the aligned start of an allocation large enough to hold a footer, as needed to safely `dealloc` the chunk, and the refinement `okFinger` keeps the bump finger within that allocation. The list of chunks is built at run time and is unbounded, and spatial safety requires *every* chunk in it to be a valid `ChunkFooter`. Instead of an inductive predicate over the list, Centrifuge attached this property, `okFooter`, to the *type* of the pointers stored in the `prev` field of `ChunkFooter` and the `footer` field of `Bump`. As dereferencing such a pointer yields a `ChunkFooter` whose `prev` field again has the refined type, the *global invariant* holds of every link reachable from a `Bump`, simply via typing.

## 5.2 Traits

Idiomatic Rust code, including the very low-level crates that we analyzed, relies heavily on *traits* to abstract over different types that share common behavior.

**Associated refinements.** A `SmallVec<A>` is generic over the type `A` of its inline buffer, which implements the `Array` trait, *e.g.*, `[u32; 8]`, whose method `size()` returns the number of elements the array can hold. The specifications of `SmallVecData` (Figure 6) need to refer to this capacity, but `A` is abstract, and so has no fields or indices to talk about. Instead, Centrifuge declared an *associated refinement* `size()` on the `Array` trait (Figure 8): a refinement-level function that every implementation of the trait must define. It then specified that the method `size()` returns exactly `Self::size()`. Next, it defined the `final` associated refinements `in_cap` and `heap_cap` in terms of `size` and the size of the element type, which give the number of elements that fit inline and in a

```
#[assoc(
    fn size() -> int;

    final fn in_cap() -> int {
      if Self::Item::size() > 0 { Self::size() }
      else { usize::MAX }
    }
    final fn heap_cap(bytes: int) -> int {
      let size = Self::Item::size();
      if size > 0 { bytes/size } else { usize::MAX }
    }
    final fn real_cap(cap: int) -> int {
      max(cap, Self::in_cap())
    }
)]
unsafe trait Array {
  type Item;
  fn size() -> usize[Self::size()];
  // ...
}
```

Figure 8. Associated refinements for the `Array` trait.

```
#[assoc(fn size() -> int { N })]
unsafe impl<T> Array for [T; N] {
  type Item = T;
  fn size() -> usize { N }
  // ...
}

impl<A: Array> SmallVec<A> {
  fn inline_capacity() -> usize[A::in_cap()] {
    if mem::size_of::<A::Item>() > 0 { A::size() }
    else { usize::MAX }
  }
  fn from_buf(buf: A) -> SmallVec<A>
    requires A::size() == A::in_cap()
  {
    let buf = MaybeUninit::new(buf);
    let data = SmallVecData::from_inline(buf);
    SmallVec { capacity: A::size(), data }
  }
}
```

Figure 9. Impl-block and Client for the `Array` trait.

heap allocation of `bytes` bytes, respectively. It also defined `real_cap`, the number of elements that the current buffer can hold, inline or on the heap. The first two are `usize::MAX` when the elements are *zero-sized*: such elements need no storage, so any number fit in any buffer. As they are `final`, implementations cannot override them.

**Implementations and Clients.** Each *implementation* of the trait defines `size` in terms of its own type: for the array `[T; N]`, it is `N` (Figure 9). Flux checks the methods of the `impl` against the trait's signatures with this definition substituted in, so `size()` must return `N`, which it does. As `smallvec` uses a macro to generate one `impl` per supported length `N`, the associated refinement is written once, in the macro. Generic *client* code over `A: Array` uses the associated refinements to state and check its pointer invariants without knowing `A`. For example, Flux verifies that `inline_capacity` returns `A::in_cap()` by checking each branch against the definition of `in_cap`: `A::size()` when the elements have a non-zero size, and `usize::MAX` otherwise. Similarly, `from_buf` wraps an array `buf` as the inline storage of a new `SmallVec`. The `Inline` variant requires the buffer to fit `A::in_cap()` elements, and the precondition `A::size() == A::in_cap()` ensures that `buf`, which holds `A::size()` elements, does.

### 5.3 Contracts

Next, Centrifuge uses the refinement errors that Flux reports inside function bodies to write modular *contracts* that eliminate them, and then checks that each function's callers satisfy its precondition, strengthening its postcondition when they need more information from it.

**Pre- and Postconditions.** Consider the method `set_len` shown in Figure 10, which sets the length of a `SmallVec` without touching its elements. When the data is stored inline, the `capacity` field of the `SmallVec` holds the length, and so `set_len` overwrites it; otherwise, it updates the length stored in the `Heap` variant. Flux reports refinement errors in the body of `set_len`: the write to `capacity` must preserve the invariant that the data is inline exactly when `capacity` is at most `A::in_cap()`, and `set_heap_len` requires the new length to fit in the heap buffer. Hence, Centrifuge adds the precondition `n <= A::real_cap(sv.capacity)`, which says that the new length is at most the number of elements that the current buffer can hold, inline or on the heap. Next, Flux checks the callers of `set_len`, such as `drain`, which removes the elements in a `range` and returns an iterator over them. `drain` satisfies the precondition of `set_len` via the runtime check `start <= end && end <= len`, and the invariant that the length is at most the capacity. However, after the call, `drain` uses `add` and

```rust
fn eqCap(sv: SmallVec, v: SmallVec) -> bool {
 A::real_cap(v.capacity) == A::real_cap(sv.capacity)
}

impl<A: Array> SmallVec<A> {
  unsafe fn set_len(self: &mut Self[@sv], n:usize)
    requires n <= A::real_cap(sv.capacity)
    ensures self:Self{v: A::len(v)==n && eqCap(v,sv)}
  {
    if self.spilled() { self.data.set_heap_len(n) }
    else { self.capacity = n }
  }

  fn drain(&mut self, range: R) -> Drain<'_, A>
    where R: RangeBounds<usize>
  {
    let len = self.len();
    let (start, end) = // the bounds of `range`
    assert!(start <= end && end <= len);
    unsafe {
      self.set_len(start);
      let p = self.as_ptr().add(start);
      let s = slice::from_raw_parts(p, end - start);
      Drain { tail_start: end, tail_len: len - end,
                iter: s.iter(), .. }
    }
  }
}
```

Figure 10. Contract for `SmallVec::set_len`, and its use in `drain`.

```rust
fn base_of(b: ptr, q: ptr) -> bool {
  b.base == q.base && b.addr == b.base &&
  b.addr + b.size == q.addr + q.size
}

fn same_buf(q: ptr, p: ptr) -> bool {
  q.base == p.base &&
  q.addr + q.size == p.addr + p.size
}



unsafe fn promotable_to_vec(
  shared: *mut[@sp] (),
  ptr: *const[@p] u8, len: usize{okPtr(p, len)},
  f:fn({*mut[@q] ()|!even(p.base) => q.addr == q.base})
     -> *mut{b: base_of(b, q)} u8
  ) -> Vec<u8>
  requires
    (!even(sp.addr) => same_buf(sp, p)) &&
    (!even(p.base) => sp.addr == sp.base)
{
  ... // case: buffer already shared
  let buf = f(shared);
  let cap = ptr.offset_from(buf) as usize + len;
  ptr::copy(ptr, buf, len);
  Vec::from_raw_parts(buf, len, cap)
}
```

Figure 11. Rebuilding a `Vec` from a `Bytes` handle with a refined function pointer `f`.

`from_raw_parts` to build a slice of the `end - start` elements starting at `start`, which is in bounds only if the buffer can still hold `end` elements. If `set_len` only promises that `self` is *some* valid `SmallVec`, whose capacity is unknown, Flux reports errors at both calls. Hence, Centrifuge strengthens the postcondition to say that the new length is `n` and that the capacity is unchanged, from which the bounds follow, as `end <= len <= A::real_cap(sv.capacity)`.

**Function Pointers.** Figure 11 shows `promotable_to_vec`, which converts a `Bytes` handle that was built from a `Vec` back into a `Vec`. For such a handle, the `data` word stores the base of the underlying buffer in one of two ways: if the base is even, `data` holds it with its low bit set as a tag, and if the base is odd, there is no spare bit, so `data` holds the base itself. The two representations differ only in the function pointer `f` that determines *how* the base is recovered from the `data` word.

Flux supports refined function-pointer types `f: fn(I) -> O` where `I` and `O` are refined types that can serve as the precondition and postcondition of `f`. Centrifuge gave `f` a precondition that *depends upon* `p`, an earlier argument of `promotable_to_vec`, to say that if the buffer's base is odd, the word passed to `f` must already be the untagged base. This dependent precondition lets the odd client pass a function that requires an untagged word, while the even client may pass one that requires nothing. Centrifuge annotated the *result* of `f` with `base_of(b, q)`, stating that the returned pointer `b` is the base of the allocation that the `data` word `q` points into, and ends where `q` ends. Next, it gave `promotable_to_vec` the precondition `okPtr(p, len)`, and `same_buf(sp, p)` stating that a tagged `data` word lies in the same allocation as `ptr`, with the same end. Together, these make the pointer operations in the body safe: `offset_from` requires `ptr` and `buf` to have the same base, and `ptr::copy(ptr, buf, len)` requires both to be valid for `len` bytes, which holds for `ptr` by `okPtr`, and for `buf` as it starts at the base and ends where `ptr` ends.

```rust
unsafe fn write_iter<I: Iterator<Item = T>>(
  &mut self[@d],
  dst: usize{dst + I::size(it) <= capacity(d)},
  iter: I[@it],
  written: &mut usize
)
{
  for (i, element) in iter.enumerate() {
    // SAFETY: dst + i < capacity
    self.buffer_write(dst + i, element);
    *written += 1;
  }
}
```

Figure 12. `VecDeque::write_iter` writes a generic iterator's values into the deque.

```rust
#[refined_by(start: ptr, end: ptr)]
#[invariant(0 < T::size())]
#[invariant((end.addr - start.addr) % T::size() == 0)]
struct RawValIter<T> { start: *const T, end: *const T }

impl<T> Iterator for RawValIter<T> {
  fn next(self: &mut RawValIter<T>[@old]) -> Option<T> {
    if self.start == self.end { return None; }
    let old = self.start;
    self.start = self.start.offset(1);
    return Some(ptr::read(old));
  }
}
```

Figure 13. `RawValIter::next` requires modular arithmetic for alignment.

### 5.4 Synthesis

Flux *implicitly* synthesizes refinements such as loop invariants, to avoid cluttering the code with explicit refinements that hinder readability.

**Loop Invariants.** `VecDeque::write_iter` (Figure 12) copies the items of an arbitrary iterator into consecutive slots of the deque's buffer, starting at `dst`, using `buffer_write`, whose precondition is that `dst + i` is less than the deque's `capacity`. Centrifuge first translates the method's documentation, “assumes capacity is sufficient”, into the precondition `dst + I::size(it) <= capacity(d)`, using the associated refinement `size` of the `Iterator` trait from `flux-core`. To bound `dst + i` inside the loop, Flux then needs the invariant `i + I::size(inner) == I::size(it)`, which relates the iterator `inner` that remains after `i` steps to the original `it`. Centrifuge supplies this as a `qualifier` hint [44], a template from which Flux synthesizes the invariant:

```rust
qualifier SzEq<I>(i: int, it: I, f: int -> int, it0: I) { i + f(it) == f(it0) }
```

The invariant relates the *same* iterator at *different* points in time, which is hard to state in the code itself, but easy to express as a qualifier for Flux to instantiate.

## 6 Improvisation

Verification was not all smooth sailing. Spatial safety often requires reasoning about bit-level operations or non-linear or modular arithmetic which choke SMT solvers. In other cases, the verification requires reasoning about concurrent operations which Flux simply does not support. Next, we show how we navigated these choppy waters with novel verification techniques and API design.

### 6.1 Properties for Bitwise Operations

Low-level code often packs several fields into one machine word using shifts and masks, and the safety of the code depends on what the packed fields contain. For example, recall that `promotable_to_vec` (Figure 11) elides the case where the `Bytes` handle has already been promoted to a shared buffer. The function distinguishes the two cases by testing the low bit of the `data` word, which is clear for a pointer to an aligned `Shared` header and set for a pointer into the buffer:

```rust
let kind = ptr_as_usize(shared) & KIND_MASK;  // KIND_MASK = 1
if kind == KIND_ARC { shared_to_vec_impl(shared.cast(), ptr, len) }
else { let buf = f(shared); ... }             // as before
```

The precondition of `promotable_to_vec` is in terms of the word's *parity*: the clauses are guarded by `!even(sp.addr)`, where `even(n)` abbreviates `n % 2 == 0`. Though SMT solvers support bit-vector operations, combining these with plain (unsigned) integers (representing Rust's `usize` values) makes SMT queries prohibitively expensive! Hence, Flux treats bitwise operations on integers as *uninterpreted* by default, and so cannot reason that the mask yields the parity. This reasoning gap triggers a flurry of refinement errors on code relying on arithmetic properties of bit operations that made Centrifuge abort on those functions.

**Properties.** We circumvent this limitation by extending Flux with `property` declarations `property Name[op](x, y) { <pred> }` which specify that the predicate `pred(x, y)` holds for every use of the operator `x op y` in the Rust code, by giving `op` an output type derived from `pred`. We can compose multiple properties for an operator, simply by conjoining their predicates. Now, Centrifuge could analyze the errors to generate declarations like the following, which it separately proves as theorems in Lean, and which then allow Flux to verify the relevant code.

```
property Mask1[&](x, y)      { 0 <= x => [&](x, 1) == x % 2 }
property Mask31[&](x, y)     { 0 <= x => [&](x, 31) == x % 32 }
property OrDisjoint[|](x, y) { (x % 32 == 0 && 0 <= y && y < 32) => [|](x, y) == x + y }
```

## 6.2 Axioms for Non-linear and Modular Arithmetic

Pointer alignment requires non-linear or modular arithmetic, which is undecidable in general and often makes SMT solvers *diverge*. For example, Figure 13 shows the by-value iterator `RawValIter` from the `Vec` implementation in the Rustonomicon [1], which is used by both `IntoIter` and `Drain`. The iterator holds two pointers `start` and `end` into the buffer, and its invariant says that the remaining `end - start` bytes lie within `start`'s allocation and are a *whole number* of elements, *i.e.*, `(end.addr - start.addr) % T::size() == 0`. To show that `ptr::read(old)` in `next` is in bounds, Flux must deduce that the remaining distance `d`, which is positive as `start != end`, is at least one element, and to re-establish the invariant after `start` moves by one element, that `d - T::size()` is also a multiple of `T::size()`. The resulting queries are non-linear, making both Z3 and CVC5 hang.

**Uninterpreted Operators and Axioms.** We circumvent this limitation by extending Flux in two ways. First, we equip Flux with an option that allows it to treat operators like `/` or `%` as *uninterpreted*, so that the resulting SMT queries are efficiently decidable (but imprecise). Next, we implemented a way to lazily specify semantics for uninterpreted operators using declarations `axiom Name(x, ...) { <pred> }`, which state that `pred` holds for *all* values of its parameters. Flux passes each axiom to the SMT solver as a universally quantified formula, together with an instantiation *pattern*: the set of terms whose occurrence in a query *triggers* an instance of the axiom [10, 33], chosen so that the axiom is instantiated only finitely often. Now, Centrifuge could analyze the failing constraints to generate (and verify in Lean) axioms like:

```
axiom ModPosGe(x: int, c: int) { (c > 0 && x > 0 && [%](x, c) == 0) => x >= c }
axiom ModPeriodic(x: int, y: int, c: int) { (c > 0 && y == x - c) => [%](y, c) == [%](x, c) }
```

Unlike a `property`, which is attached to the uses of a *single* source-level operator, an axiom can relate *several* applications of an operator to each other at the constraint level. `ModPosGe` shows that a positive multiple of the element size is at least one element, so `ptr::read(old)` is in bounds. `ModPeriodic` re-establishes the invariant of `RawValIter` after `start` moves, by relating the remainder `d % T::size()` in the old state to `(d - T::size()) % T::size()` in the new one. Hence, uninterpreted operators combined with `axiom` hints *lazily* encode the required properties of operators, with Centrifuge providing the exact hints needed to efficiently verify the code.

### 6.3 Interfaces

Sometimes Centrifuge hit rough weather due to limitations in Flux's modeling of Rust's semantics, and the solution was refined APIs that gave Flux the invariants needed to prove pointer safety. For example, recall from Figure 4 that the `data` word of a `struct Bytes` stores the underlying buffer (as opposed to the current *view* held by `ptr`) via an `AtomicPtr<()>`, which is either a pointer into a buffer or a pointer to a `Shared` header. The `data` word can change under the handle's feet: the first clone of a handle built from a `Vec` *promotes* it, allocating a reference-counted `Shared` header and swapping a pointer to the header into the word with `compare_exchange`, all while other handles may be loading the same word on other threads. Flux does not reason about the contents of shared memory under concurrency, which led Centrifuge to `ABORT` on methods that `load`-ed the contents of the `data` word and then performed various pointer operations on the result.

**Refined Atomic Pointer APIs.** At this juncture, old-fashioned human neurons had to step in to tell Centrifuge that *every value* stored in the `data` word (and hence, every *load*-observable value) satisfied an invariant needed to prove safety downstream. This allowed Centrifuge to (1) index the `AtomicPtr` with a pair of *ghost* values `base` and `end` naming the pointee's bounds; (2) define a predicate `data_inv` relating the pointee's value to the bounds; (3) refine the methods used to construct a `new` `AtomicPtr` and to subsequently update it via a concurrent `compare_exchange` to *require* that the constructed values always satisfied the `data_inv` predicate, and finally (4) refine the method used to `load` an `AtomicPtr`'s value to *ensure* that it satisfied `data_inv`. The `data` field of `struct Bytes` (Figure 4) has type `AtomicPtr<()>[dbase, dend]`, where the cell's indices are exactly the handle's ghost bounds, providing Flux, via the `data_inv` predicate, with the information needed to verify the safety of the operations done by `Bytes`'s virtual `Vtable` methods (§5.3).

## 7 Limitations

Sometimes Centrifuge got stuck not because it failed to find why the code is safe, but because Flux cannot express that reason as a type. When Centrifuge hit such a wall, it distilled the failure into a minimal reproduction, tried the alternative encodings, and then either worked around it, with source changes that we approved, or marked the code `trusted`, recording the reason.

### 7.1 Weak vs. Strong References

Strong references are Flux's general mechanism for tracking the value behind a mutable reference [24]. In argument position, `&strg T[@v]` lets a function track the pointee's current value and constrain it in the pre- and postconditions. Flux accepts `&strg` only on arguments, and mutable references in any other position must be *weak*. A weak reference only requires each value written through it to satisfy the invariant expressed in its pointee type, and it does not propagate the value written back to the place it was borrowed from.

**Output references.** Figure 14 shows a pattern in `SmallVec` that exposes the limitation when returning mutable references. To abstract over whether its data is inline or on the heap (Figure 6), the library defines the function `triple_mut` that returns a `&mut usize` to the length (alongside its capacity and pointer), letting callers read or update it directly. The best type Flux can give the reference is the weak `&mut usize{len: len <= cap}`, which bounds *every* length by the capacity, but does not identify any particular one. Consider `truncate`, which pops elements off the end of the vector until its length is at most the specified `len`. The new length is written through `len_ptr`, but once the borrow ends, all Flux knows about the length of `self` is that it is at most the capacity, so it cannot prove the function's postcondition.

We can often work around this limitation by rearranging the code so that the update goes through a *strong* reference, i.e., through a function that takes the data as a `&strg` argument. The version on the

```rust
fn triple_mut(self: &mut Self[@sv]) -> (NonNull<A::Item>, &mut usize{n: n <= cap(sv)}, usize);

fn set_len(self: &strg Self[@sv], n: usize{n <= cap(sv)}) ensures self: Self{v: A::len(v) == n};
```

```rust
fn truncate(self: &mut Self, len: usize)
  ensures self: Self{v: A::len(v) <= len}
{
    let (ptr, len_ptr, _) = self.triple_mut();

    while len < *len_ptr {
        let last_index = *len_ptr - 1;
        *len_ptr = last_index;

        ptr::drop_in_place(ptr.add(last_index));
    }

}
```

```rust
fn truncate(self: &mut Self, len: usize)
  ensures self: Self{v: A::len(v) <= len}
{
    let (ptr, len_ptr, _) = self.triple_mut();
    let mut len_ptr_val = *len_ptr;
    while len < len_ptr_val {
        let last_index = len_ptr_val - 1;
        *len_ptr = last_index;
        len_ptr_val = last_index;
        ptr::drop_in_place(ptr.add(last_index));
    }
    self.set_len(len_ptr_val);
}
```

Figure 14. Limitation of weak references in return position. `triple_mut` returns a weak mutable reference to the length, while `set_len` updates it strongly. The original `truncate` (left) cannot propagate the new length back to `self`; the verified version (right) re-states it with `set_len`.

```rust
fn get_unchecked(&[T][@n], i: usize{i < n}) -> &T;

fn swap_remove_unchecked(self: &strg VecView<T>[@n], i: usize{i < n}) -> T ensures self: VecView<T>[n - 1];
```

```rust
#[refined_by(idx: int, len: int)]
#[invariant(idx < len)]
struct OccupiedEntry<'a, K, V> {
    idx: usize[idx],
    map: &'a mut LinearMapView<K, V>[len],
}
```

```rust
impl<'a, K, V> OccupiedEntry<'a, K, V> {
    fn get(&self) -> &V {
        unsafe { &self.map.buffer.get_unchecked(self.idx).1 }
    }

    #[trusted]
    fn remove_entry(self) -> (K, V) {
        unsafe { self.map.buffer.swap_remove_unchecked(self.idx) }
    }
}
```

Figure 15. Limitation of weak references in struct fields. `LinearMap`'s occupied entry refines the `&mut` field by a fixed length which suffices for `get`, but not for `remove_entry`, which decrements it.

right in Figure 14 shows how we rearranged `truncate` to track the length in a local variable through the loop and added an extra call to the strong setter `set_len`. The call is redundant at run time, as the loop must still write the length through the pointer to be panic-safe. Many other functions use a similar rearrangement.

**References in struct fields.** Figure 15 shows a case in `heapless` where a `&mut` is not returned by a function but stored as a field of a struct, which also forces it to be weak. A `LinearMap` implements a map by linear search into an array, and its entry API returns an `OccupiedEntry` holding a `&mut` to the array together with the position `idx` of the entry in the array, which the API never changes. The safety of the accesses relies on `idx` being smaller than the length of the array. To express this restriction, Flux forces us to pick an invariant for the weak reference to be able to mention its value, however, there is no invariant that works for the entire API.

To work around it, we picked an (extremely) strong invariant that ensures the length never changes (expressed by indexing with a fixed `len`). This invariant holds for all methods except

```rust
#[refined_by(len: int, buf: ..)]
struct CoreMap<K, V, const N: usize> {
  entries: Vec<Bucket<K, V>, N, usize>[len, buf],
  indices: [
    Option<Pos{p: pos_index(p.nz) < len}>; N
  ],
}
```

```rust
struct Shared { buf: *mut u8,
                cap: usize,
                ref_cnt: AtomicUsize }

// requires len <= (*shared).cap
unsafe fn shared_to_vec_impl(shared: *mut Shared,
                             ptr: *const u8,
                             len: usize) -> Vec<u8>
```

Figure 16. **Left:** The slots of `CoreMap` use parametric arrays to express a bound on every element. **Right:** Converting a shared buffer into a `Vec` needs a precondition relating `len` to the `Shared` behind the raw pointer.

`remove_entry`, which breaks it when decrementing the length by one. Breaking the invariant is fine because `remove_entry` takes the entry by value so no one can observe the reference after the call, but Flux has no way to drop the invariant so we had to mark `remove_entry` as `trusted`.

**Addressing the limitation.** To address this limitation, we would need a mechanism to describe the effect of a mutable reference when it *expires*, such as *prophecies* [8, 31], which model a `&mut` as a pair of its current value and the final value it will hold when the borrow ends.

## 7.2 Parametric Arrays

Flux exploits parametricity to give concise specifications for arrays and slices. Arrays `[T; N]` and slices `[T]` have a single element type `T`, and instantiating it with a refined type gives an invariant over *every* element, without quantifiers. For example, `CoreMap` (Figure 16, left), an internal struct used in `heapless`, keeps a vector of `entries` together with a table of *slots*, each of which optionally holds a *valid* index into `entries`. This invariant can be concisely expressed by instantiating the array with the type `Option<Pos{p: pos_index(p.nz) < len}>`, expressing that every `Pos`, if present, must hold an index smaller than the length of `entries`. Growing `entries` only *weakens* the element type, so after `insert`, Flux re-types the whole array via (covariant) subtyping.

**Strengthening the element type.** Shrinking `entries` goes the other way, as the element type must be strengthened to the shorter length. Parametricity can accommodate this when the array is updated *atomically*. For instance, the method `clear` first replaces every slot with `None` in a single assignment, re-typing the whole array at once. In contrast, `truncate` clears slots one at a time in a loop, so the code requires a quantified invariant in the loop to express that only part of the array has been updated to the stronger type, which Flux cannot express, making us abort on `truncate`.

**Addressing the limitation.** This is limited by a design choice in Flux that refines arrays by their length alone and leaves their elements to the single element type. A more expressive design would also refine arrays by their *contents*, for instance by the sequence of their elements, so that invariants can talk about individual positions and relate different elements. Such invariants are quantified, which SMT solvers handle poorly, but they could be discharged by exporting the verification conditions to Lean, as we already do for the facts of §6.1 and §6.2.

## 7.3 References behind Raw Pointers

Flux-Ptr refines a raw pointer by its allocation, not by the index of its pointee. Dereferencing a `*mut T` yields some value of type `T`, which satisfies the invariants of `T`, so facts internal to the pointee are available, as with the chunk footers of `bumpalo` (§5). This suffices for collections like `Vec` and `VecDeque`, whose safety depends only on where their pointers point. It falls short when safety depends on a relation between the pointee and values outside it.

**Example.** When several `Bytes` views (Figure 4) share a buffer, the buffer is owned by a reference-counted `Shared` header (§6.3), which records the buffer `buf` and its capacity `cap`. The function `shared_to_vec_impl` (Figure 16, right) converts such a shared buffer back into an owned `Vec`, keeping only the bytes of one view, given by a pointer `ptr` and a length `len` that lie *inside* the buffer. Because a `Vec` must start at the beginning of its allocation, when no other view holds the buffer, the function moves the viewed bytes to the front with `ptr::copy(ptr, buf, len)` and returns a `Vec` that owns `buf`. This copy writes `len` bytes starting at `buf`, so it needs `len <= buf.size`. Refining `Shared` with the invariant `cap <= buf.size` would supply half of this, as a fact internal to the pointee. The other half, `len <= cap`, follows from the view lying inside the buffer, so it holds at every call site, but it relates an argument to the *pointee* of another argument, `len <= (*shared).cap`, and thus cannot be written in the signature, making Centrifuge abort on `shared_to_vec_impl`, and similar code.

**Addressing the limitation.** This too stems from a design choice: Flux-Ptr targets *spatial* safety (§3.1), so it refines a pointer by where it points, not by what it points to. Tracking the pointee's value, as needed for `len <= (*shared).cap`, would also require tracking ownership and aliasing, perhaps using separation logic [16], or via a refined API as for `AtomicPtr` (§6.3).

# 8 Evaluation

We evaluate Centrifuge and Flux-Ptr by asking two questions.

(1) Can Centrifuge and Flux-Ptr check real-world, production unsafe Rust code?
(2) Can Centrifuge and Flux-Ptr find real bugs?

To answer the first question, we run Centrifuge on 17 widely used crates that rely on raw pointers, totalling 31K lines of code. We find that Centrifuge successfully verifies 4,481 functions against the Flux-Ptr specifications, covering 85% of the total code (§8.1). To answer the second question, we manually examined the functions that Flux reports as violating their specifications. We find 12 bugs in 8 crates, each of which has between 3.5M and 1.5B downloads on crates.io. 10 of these bugs were previously unknown; the other two had already been reported upstream by other users when we found them (§8.2).

**Machine setup.** We run all experiments on a laptop with a 13th Gen Intel Core i5-1340P (12 cores, 16 threads, up to 4.6 GHz) and 32 GB of RAM, running Ubuntu 22.04.5 LTS (Linux 6.8). We build Flux against the Rust `nightly-2026-10-22` toolchain, and use Z3 4.15.8 as the SMT solver. Verification times in Table 1 are the wall-clock time of a single `cargo flux` run per crate, with a per-function timeout of 10 minutes; no function exceeded it. Annotations were generated by Centrifuge using Claude Opus 5.5.

## 8.1 Can Centrifuge check real code?

To assess whether Centrifuge can use Flux-Ptr to verify real-world production code, we ran Centrifuge on 17 widely used crates (Table 1), chosen based on two criteria: (1) they must do non-trivial unsafe pointer operations and (2) the crates must be used in practice (the crates above range from 3.5M to 1.5B downloads on crates.io, with a median of 341M and a mean of 548M). These crates implement specialized memory allocators (bumpalo [12], dlmalloc-rs [5]), optimized data structures and strings (arrayvec [53], tinyvec [29], compact_str [54]), lock-free concurrency (ringbuf [15]), compression (lz4_flex [49]), and Rust interfaces to sockets and unsafe I/O operations (socket2 [47], tokio-uring [55]). These crates range from 537 to 4057 LoC (median 1479, mean 1850).

**Cost: Time and Tokens.** For all crates, Centrifuge took under 4 hours of wall-clock time and cost under 25$ in API-priced Opus 5.5 tokens. In that time, Centrifuge wrote 3,018 lines of Flux annotations on checked code, about one line for every nine lines of checked code (11.3%). This ratio

varies widely, from 4 lines (0.5%) in `ringbuf` to 657 lines (33.2%) in `vec_deque`. As discussed in §1, these annotations need not be audited unless they become contracts on a crate's public API. Flux took between 0.6 and 18.7 seconds (median 3.1s, mean 6.1s) to verify each crate.

**Verification Coverage.** For each of these crates, Centrifuge successfully verified between 54 and 688 functions (mean 264, median 186), verifying 91.6% of all functions overall. When analyzed not by number of functions, but by LoC, Centrifuge successfully verified 26732 out of 31456 (85.0%) LoC. This gap between % function verified and % Loc verified makes intuitive sense: large functions are harder to verify, and because a single unprovable obligation forces the entire function to be trusted, each failure requires trusting many lines of code. For example, `smallvec`'s `insert_many` is 63 lines long, but because it depends on one signature that returns a `&mut` rather than a `&strg` reference (§7.1), all 63 lines must be trusted. Centrifuge successfully verified over 90% of functions in our analyzed crates. Next, we explain the breakdown of the functions that Centrifuge was unable to prove.

**1. Internal Compiler Errors.** The first category of errors are internal compiler errors (ICE) in which the Rust code triggers a failure in Flux itself. Such errors are expected when applying Flux to a large corpus of low-level production codebases: Rust is an exceptionally complex language, and while Flux is relatively mature for a formal verification toolchain (it has been under development for over 5 years and has previously been used to verify production codebases [37, 43]), it is ultimately still an academic tool. Throughout our evaluation, Centrifuge discovered 50 cases in our corpus that triggered ICE. This does not mean we found 50 bugs in Flux. Indeed, all 50 ICEs fall into only 6 unique crash sites in Flux, and 40 of these ICEs can be attributed to a single unsupported feature in Flux: unsized coercions, which convert a value to a dynamic trait object (in Rust, `dyn Trait`) or to a struct whose last field is dynamically sized.

**2. Aborts.** The 291 aborts represent cases where Flux processed a function without crashing, but Centrifuge failed to verify it. Of these aborts, 133 stem from the three limitations of Flux described in §7. 49 arise because a mutable reference that is returned or stored in a struct field, as in entry, guard and drain types, must be weak, so Flux cannot track the values written through it (§7.1). 44 arise because Flux refines arrays only by their length, so it cannot express facts about their contents, such as the number of occupied slots or relations between elements (§7.2). 40 arise because Flux-Ptr refines a raw pointer by its allocation rather than its pointee, so a signature cannot relate the pointee to other values (§7.3). A further 55 can be attributed to miscellaneous shortcomings of the spatial provenance model, in particular, Flux-Ptr does not reason about fat pointers (where metadata is stored in the bits of the pointer itself) or integer-to-pointer conversions.

Finally, the remaining 103 aborts are cases in which Centrifuge in principle could have verified the functions, but could not find the correct solution. One example is the `LinkedList` data structure in the `intrusive-rs` crate. Generally, our Flux-Ptr model is not strong enough to prove correctness of the list: each node in the `LinkedList` sits behind the previous node's pointer, and per §7.3, this is out of scope for Flux-Ptr. What Centrifuge failed to find is that by refining `LinkedList` by whether it was empty or not (*i.e.*, whether the first pointer is null) is both expressible in Flux-Ptr and sufficiently strong to prove the correctness of 4 more functions! These sorts of issues may be fixed with further engineering, or running Centrifuge for longer, but we leave that to future work.

**3. Assumptions.** The third category of trusted functions are not failures but deliberate assumptions. Unlike aborted functions, which Centrifuge failed to verify, an assumed function is trusted by design: it states a fact that Flux cannot check but that its callers rely on, so assumptions extend the trusted computing base beyond the `flux-core` specifications. We therefore manually inspected each of the 47 assumptions. They fall into three groups. 23 state facts about pointers that Flux-Ptr cannot derive: casts between the representations of a type, justified by an enum discriminant, that two buffers do not overlap, that a pointer survives a round trip through an integer, and that a pointer obtained from a live reference is valid. These mirror the limitations of §7.3: where some functions abort because Flux-Ptr cannot express a fact, Centrifuge could isolate the same fact in other functions as a small assumption. 14 are contracts of library code that `flux-core` does not yet specify, such as facts about iterators, the buffer behind a `Vec`, or the allocator. The final 10 state facts that Flux can express but cannot prove from the code. For example, Centrifuge sometimes introduces *ghost state*, which exists only in the specification. Because ghost state has no counterpart in the code, Flux cannot check that it is updated correctly and must trust the annotations that update it. 25 of the 47 assumptions come from a single crate, `compact_str`, which uses casts and transmutes to convert between inline and heap representations.

| Crate | Time (s) | Checked fns | Trusted fns | ICE | Abort | Assumed | Bug | Checked spec lines | Checked LOC | Total LOC | % LOC Checked |
|---|---|---|---|---|---|---|---|---|---|---|---|
| `arrayvec` [53] | 1.9 | 143 | 21 | 0 | 20 | 1 | 0 | 53 | 556 | 789 | 70.5 |
| `bumpalo` [12] | 15.9 | 186 | 17 | 0 | 15 | 0 | 2 | 211 | 1272 | 1479 | 86.0 |
| `bytemuck` [30] | 0.8 | 98 | 1 | 0 | 1 | 0 | 0 | 20 | 591 | 596 | 99.2 |
| `bytes` [56] | 7.4 | 688 | 25 | 0 | 18 | 7 | 0 | 373 | 2765 | 3020 | 91.6 |
| `compact_str` [54] | 7.4 | 270 | 58 | 5 | 26 | 25 | 2 | 375 | 1669 | 2070 | 80.6 |
| `dlmalloc-rs` [5] | 7.7 | 177 | 10 | 0 | 9 | 0 | 1 | 81 | 1660 | 1693 | 98.1 |
| `heapless` [45] | 9.0 | 621 | 82 | 20 | 57 | 3 | 2 | 217 | 3198 | 4057 | 78.8 |
| `intrusive-rs` [7] | 2.2 | 469 | 7 | 0 | 7 | 0 | 0 | 375 | 3700 | 4005 | 92.4 |
| `lz4_flex` [49] | 17.6 | 81 | 17 | 0 | 16 | 0 | 1 | 140 | 439 | 919 | 47.8 |
| `ringbuf` [15] | 0.9 | 235 | 14 | 0 | 9 | 0 | 5 | 4 | 888 | 989 | 89.8 |
| `slab` [57] | 0.6 | 54 | 19 | 0 | 18 | 0 | 1 | 19 | 277 | 537 | 51.6 |
| `smallvec` [51] | 5.6 | 167 | 11 | 2 | 6 | 3 | 0 | 218 | 757 | 925 | 81.8 |
| `socket2` [47] | 1.7 | 384 | 7 | 0 | 6 | 0 | 1 | 51 | 2592 | 2623 | 98.8 |
| `thin-vec` [34] | 0.7 | 172 | 28 | 0 | 27 | 0 | 1 | 17 | 723 | 1029 | 70.3 |
| `tinyvec` [29] | 3.1 | 152 | 8 | 0 | 8 | 0 | 0 | 140 | 1107 | 1254 | 88.3 |
| `tokio-uring` [55] | 1.8 | 347 | 41 | 18 | 17 | 0 | 6 | 67 | 2558 | 3044 | 84.0 |
| `vec_deque` [48] | 18.7 | 237 | 44 | 5 | 31 | 8 | 0 | 657 | 1980 | 2427 | 81.6 |
| **Total** | **103.0** | **4481** | **410** | **50** | **291** | **47** | **22** | **3018** | **26732** | **31456** | **85.0** |

Table 1. Per-crate results of running Flux on the benchmark crates.

**4. Bugs.** The fourth category of trusted functions are those that have bugs that have not yet been upstreamed into the crates Flux is checking. Overall there were 22 of these trusted functions. Importantly, this does not mean that there were 22 unique bugs, but only that we could not verify 22 functions due to existing bugs. We are in the process of getting all these fixes upstreamed (§8.2).

## 8.2 Bugs

While the goal of Centrifuge is to verify systems, it naturally doubles as a bug-finding tool when it fails to verify the system due to genuine incorrectness. In the process of verifying the 17 crates of our corpus, Centrifuge found 12 bugs across 8 of these crates. Of these bugs, 6 allowed memory unsafety from safe Rust code, 3 allowed undocumented panics from public library methods, 1 caused a silent correctness bug, and 2 were miscellaneous undefined behavior (data races and hitting `unreachable_unchecked`). All of these bugs have been responsibly disclosed, and are either fixed upstream, or are in the process of being fixed by maintainers (we will add links to the upstream reports and fixes in the final version, once all fixes are merged). Five of the six memory-safety bugs are reachable from safe code through public APIs. The sixth is confined to a private module, and its only current caller cannot reach the unsafe state.

Of the 12 bugs that Centrifuge found, Centrifuge discovered 6 through the Flux-Ptr specifications. Of the 6 remaining bugs, 3 were caught by Flux's built-in integer overflow checking, and 3 were caught when Centrifuge autoformalized informal contracts in the code (a safety comment, a `debug_assert!`, and a sentinel-value convention), only to find that they were false. For example, `intrusive-rs`'s red-black tree packs each node's parent pointer and color bit into a single word, and uses the value 0 to mean that a node is in no tree. However, a red node with no parent also packs to 0, so the precondition Centrifuge autoformalized from this convention fails: such a node looks unlinked while still in the tree, so safe code can insert it into a second tree and cause a use-after-free.

## 9 Conclusions

We have shown how the endogenous verification of API contracts (Flux-Ptr) can be effectively carried out using the Centrifuge agent to help find and prevent spatial memory-safety errors in real-world Rust crates. To conclude, we reflect upon our experience to draw some informal and anecdotal lessons that might inform future work.

**Hiding helps humans; Airing helps AI.** Type checkers and verification tools, like Flux *were* designed to have concise error messages to avoid overwhelming human users with the gory innards of the internal checker state. In contrast, models appear to *benefit* from more detail [22]. To determine suitable contracts for callees, we found the agent wandering off, grepping about in random directories, trying to extract the contracts from crate metadata. Work proceeded far more swiftly after we modified Flux so each verification error verbosely detailed the contracts of all the callees, and a checker trace spelling out what Flux “knows” at each code statement.

**The Need for Speed.** A key lesson of this experience is that LLMs can crank out specifications vastly faster than humans, and hence, also greatly benefit from faster verification times, that help them quickly iterate to the “right” annotation. Specifically, we found it useful to set short timeouts (*e.g.* 15s per function) to ensure rapid iteration and prevent the agent from dawdling while the SMT solver was diverging on some non-linear arithmetic reasoning, that could be modularly isolated to a particular function that could be proved in Lean and then back in SMT (§6.2).

**Corral what needs Auditing.** Another benefit of modular verification is that it lets us cleanly isolate the assumptions that need human auditing as function signatures that can be rounded up for review in a single place and then ideally, upstreamed into a centralized specification like Flux-Ptr which can then be widely reused. Crucially, this means that the vast majority of annotations generated by the AI are then, not “load-bearing”, to use the phrase popularized by that leading philosopher of our time, meaning, they are simply untrusted hints needed to complete verification.

**Contracts as Verified Chain of Thought.** Finally, we *speculate* that modular contracts act as a kind of *verified* chain of thought for finding bugs. Rather than hunting for syntactic vulnerability patterns or directly fuzzing or searching for paths leading to failure, Centrifuge starts from the Flux-Ptr contracts at the leaves of the call graph and works its way up, pushing proof obligations from callee to caller. When an obligation cannot be discharged, the failure pinpoints a single function and a single unproven fact, from which we can reconstruct a concrete bug (§8.2). In principle, humans could do this too, but writing over 3,000 lines of annotations by hand, across 17 crates, does not scale. Conversely, we conjecture that models struggle to find these bugs unaided, as doing so requires holding too much of the crate in context at once. Instead, contracts serve as intermediate scaffolding that decomposes a crate-wide reasoning problem into function-sized pieces, each small enough to fit in a context window, so that the verifier can check correctness where it holds, and we can identify a bug where it does not.

## AI Usage Statement

AI is central to this work which is about using coding agents to synthesize Flux annotations. All such annotations are untrusted: Flux checks every one, and the authors manually examined every reported bug and all trusted assumptions that extend the trusted computing base. Finally, we used AI to write the scripts that measure line counts and token costs in §8.

# A Data Availability Statement

The Flux-Ptr model of raw pointers is upstreamed into Flux and is publicly available. Upon acceptance, we will open-source Centrifuge with the annotated versions of the crates used in our evaluation.